\documentclass[trackchanges,twocolumn]{aastex7}

\renewcommand{\today}{November 30, 2026}
\submitjournal{ApJ}

\begin{document}

\title{\textbf{Frozen in Size: Rest-frame Near-infrared Size Evolution of Quiescent and Star-forming Galaxies since Redshift $z=4$ with JWST}}

\author[orcid=0009-0002-0543-8880,gname=Gourab,sname=Nandi]{Gourab Nandi}
\affiliation{Department of Physics and Astronomy, University of Missouri, Columbia, MO 65211, USA}
\email[show]{g.nandi@missouri.edu}

\author[orcid=0000-0003-2775-2002,gname=Yicheng,sname=Guo]{Yicheng Guo}
\affiliation{Department of Physics and Astronomy, University of Missouri, Columbia, MO 65211, USA}
\email[show]{guoyic@missouri.edu}

\author[orcid=0000-0002-0072-0281,gname=Farhanul,sname=Hasan]{Farhanul Hasan}
\affiliation{Space Telescope Science Institute, 3700 San Martin Drive, Baltimore, MD 21218, USA}
\email{fhasan@stsci.edu}

\author[orcid=0000-0002-6186-5476,gname=Shun,sname=Saito]{Shun Saito}
\affiliation{Institute for Multi-messenger Astrophysics and Cosmology, Department of Physics, Missouri University of Science and Technology, 1315 N. Pine Street, Rolla,
MO 65409, USA}
\email{saitos@mst.edu}

\author[orcid=0000-0003-4996-214X,gname=Sandra M.,sname=Faber]{Sandra M. Faber}
\affiliation{UCO/Lick Observatory, Department of Astronomy and Astrophysics, University of California, Santa Cruz, CA 95064, USA}
\email{faber@ucolick.org}

\author[orcid=0000-0002-7831-8751,gname=Mauro,sname=Giavalisco]{Mauro Giavalisco}
\affiliation{University of Massachusetts Amherst, 710 North Pleasant Street, Amherst, MA 01003-9305, USA}
\email{mauro@umass.edu}

\author[orcid=0000-0002-6610-2048,gname=Anton M.,sname=Koekemoer]{Anton M. Koekemoer}
\affiliation{Space Telescope Science Institute, 3700 San Martin Drive, Baltimore, MD 21218, USA}
\email{koekemoer@stsci.edu}

\author[orcid=0000-0001-8688-2443,gname=Elizabeth J.,sname=McGrath]{Elizabeth J. McGrath}
\affiliation{Department of Physics and Astronomy, Colby College, Waterville, ME 04901, USA}
\email{emcgrath@colby.edu}

\author[orcid=0000-0002-0170-5358,gname=Aldo,sname=Rodr\'iguez-Puebla]{Aldo Rodr\'iguez-Puebla}
\affiliation{Universidad Nacional Aut\'onoma de M\'exico, Instituto de Astronom\'ia, A.P. 70–264, 04510 Ciudad de M\'exico, M\'exico}
\email{rodriguez.puebla@gmail.com}

\author[orcid=0000-0003-2919-7495,gname=Christina C.,sname=Williams]{Christina C. Williams}
\affiliation{NSF’s National Optical-Infrared Astronomy Research Laboratory, 950 N. Cherry Avenue, Tucson, AZ 85719, USA }
\email{christina.williams@noirlab.edu}

\begin{abstract}

We investigate the stellar mass--size relation of galaxies across redshifts $0\leq z\leq4$ using publicly available JWST data from JADES and CEERS. We use NIRCam broad-band images to measure the rest-frame $1\,\mu m$ sizes (half-light radii)
 for $\sim 34,000$ galaxies brighter than 28 AB mag in F444W, including a statistically powerful sample of $\sim29,000$ low-mass galaxies $(10^8 \leq M_{\star} /M_{\odot} \leq 10^{9.5})$.
 We use the UVJ diagram to separate star-forming and quiescent galaxies and study the redshift evolution of the size--mass relation of both populations. The size--mass relation of star-forming galaxies is well described by a single power law across the stellar mass range of $\sim10^8$--$10^{12} M_{\odot}$ at all redshifts. The slope, normalization, and intrinsic scatter of the relation increase with cosmic time. On the other hand, quiescent galaxies require two components to characterize their size--mass relation in the low- and high-mass regimes, either as a smoothly broken power law or as a double power law. Overall, the size--mass relation of high-mass galaxies ($M_{\star} \gtrsim 10^{10} M_{\odot}$) is much steeper than that of low-mass galaxies ($M_{\star} \lesssim 10^{10} M_{\odot}$). The slope and normalization of the high-mass quiescent relation increase with cosmic time, as reported in the literature. Surprisingly, low-mass quiescent galaxies show a flatter size--mass relation, whose slope and normalization exhibit little redshift evolution. These results imply that low-mass quiescent galaxies quench more gradually than massive systems, undergoing limited structural change.
\end{abstract}


\section{Introduction} \label{sec:intro}

The size of a galaxy is a fundamental parameter of its structure and evolution. The size evolution of the stellar components of galaxies can reveal their assembly histories and how they relate to their host dark matter halos \citep{fallefstathiou80, mo98,kravtsov13,huang17,somerville18}. 
A variety of mechanisms can contribute to size growth, including major and minor mergers \citep{hopkins09,hilz13,oser12}, adiabatic expansion driven by stellar mass loss \citep{fan08,fan10}, disk instabilities \citep{bournaud07,dekel09}, and secular evolution \citep{kormendykennicutt04}. While mergers, particularly minor mergers, can build up galaxy outskirts and increase effective radii \citep{naab09}, recent work suggests that no single process dominates universally, and there is little evidence that mergers alone can explain the full range of observed size evolution \citep{hopkins10,nipoti12,newman12,wellons16}. Instead, different channels likely operate across different stellar-mass and redshift regimes, with the dominant growth pathway being mass-dependent: at the high-mass end, merger-driven accretion efficiently builds extended outskirts, whereas at lower masses internal processes (e.g., mass-loss-driven expansion, disk instabilities, and secular evolution) and environmental effects can play a larger role, motivating measurements that span a broad dynamic range in mass and cosmic time \citep{mowla19,shibuya15}.

Sizes of galaxies also shed clues on properties of their dark matter halos. Galaxy sizes are expected to scale with the halo virial radii as a consequence of the conservation of specific angular momentum during collapse \citep{mo98}, and observationally a nearly linear relation between effective radius and virial radius has been demonstrated over a wide mass range \citep{kravtsov13}. In this framework, the virial radius primarily sets the overall size scale, while variations in the halo spin parameter affect normalization and contribute to the observed scatter in galaxy sizes \citep{maccio08}.

Observations show that galaxy sizes depend heavily on stellar mass, star-formation activity, and redshift \citep{vdw14a, wuyts11}. Holding other galaxy parameters constant, galaxy sizes are larger at lower redshift; star-forming galaxies are larger than quiescent galaxies; and size correlates with stellar mass \citep{shen03, guo09, vdw14a}. 
For massive quiescent galaxies, the size-mass relation is steeper than that of their star-forming counterparts. 
A key statistic of galaxy structure is the stellar mass--size relation, a natural scaling relation that models and cosmological simulations of galaxy formation must reproduce across cosmic time. At high redshift and especially at low stellar masses, observational constraints on the mass--size relation remain sparse, limiting our ability to test how well theoretical treatments of halo growth, angular-momentum acquisition, and feedback reproduce the observed build-up of galaxy structure.

Most of the previous studies were subjected to the limitations in the \textit{Hubble Space Telescope’s (HST)} sensitivities and angular resolution. The recent launch of the James Webb Space Telescope (JWST; \citealt{gardner23}) has opened a new window to view early galaxies in exquisite detail. 
Early JWST studies (e.g., \citealt{martorano24, jia24, allen25, hamadouche25, tudorache26}) have revealed 
extended disk-like star-forming systems at early times, and hints of a flattening in the low-mass quiescent size–mass relation by $z\sim2$ \citep{vdw24}. Similar flattening at low stellar masses had also been reported in pre-JWST studies at intermediate redshifts \citep[e.g.,][]{mowla19a,nedkova21,kawinwanichakij21,cutler22} and in low-redshift galaxies \citep{lange15}. However, important limitations remain. First, most JWST structural analyses have not treated star-forming and quiescent galaxies within a unified framework across the full mass range. Second, the quiescent samples examined so far are typically restricted to relatively massive ($M_\star\gtrsim10^{10}M_\odot$) systems at high redshift \citep{ito24,ji26}, leaving the structural evolution of low-mass ($M_\star\lesssim 10^{9.5}M_\odot$) quenched galaxies largely unconstrained. Third, existing size measurements often rely on different rest-frame wavelengths across redshift \citep{nedkova21}, complicating physical interpretation because galaxy size depends strongly on the observed wavelength \citep{suess22}. As a result, despite major progress, we still lack a statistically robust, rest-frame consistent, and mass-complete view of galaxy structure, particularly for dwarfs, over $0 < z < 4$.

In this paper, we infer rest-frame near-infrared (NIR) morphologies for individual galaxies using multi-wavelength data. This work examines the size-mass relation of star-forming as well as quiescent galaxies 
out to $z = 4$. We use deep \textit{JWST} imaging data to select star-forming and quiescent galaxies at stellar masses greater than $10^{8} M_{\odot}$. We use six filters to accurately and precisely constrain the effective radii 
at rest-frame $1\,\mu m$ of $\sim 34,000$ galaxies to $z = 4$.

Throughout this paper, we assume a $\Lambda$CDM cosmology with $\Omega_{\Lambda} = 0.7 $, $\Omega_{M} = 0.3$, and $H_{0} =70$ $\text{km}$ $\text{s}^{-1} \text{Mpc}^{-1}$. All magnitudes are in the AB photometric system \citep{okegunn83}.

\section{Data and Catalogue} \label{sec:data}

The imaging data used in this work are the latest version mosaics of
the CEERS and JADES fields.

The Cosmic Evolution Early Release Science Survey (CEERS; Programme ID:1345, PI Finkelstein, \citealt{bagley23}) is an Early Release Science (ERS) JWST survey providing Near-Infrared Camera (NIRCam) imaging over the Extended Groth Strip (EGS; \citealt{davis07}) field.

The JWST Advanced Deep Extragalactic Survey (JADES; \citealt{eisenstein26}) provides ultra-deep NIRCam imaging over the Great Observatories Origins Deep Survey (GOODS; \citealt{giavalisco04}) fields previously covered by the Cosmic Assembly Near-IR Deep Extragalactic Legacy Survey (CANDELS; \citealt{grogin11, koekemoer11, guo13}
). In this work, we utilize v2.0 mosaics of GOODS-South and v1.0 mosaics of GOODS-North fields \citep{williams23,oesch23}.

For this work we used the publicly available multi-wavelength ASTRODEEP-JWST \citep{merlin24} photometric catalogs gathering data from eight JWST NIRCam observational programs, including EGS (CEERS) and the GOODS-North and GOODS-South (JADES) deep fields. To ensure uniformity across the different surveys, the images were re-projected onto a common pixel grid and smoothed to a common resolution using empirical Über-PSF models \citep{merlin24}. This allowed for consistent color measurements via fixed-aperture photometry on the PSF-matched images, which were then scaled to total fluxes. 

From the ASTRODEEP-JWST catalog, we adopt the spectroscopic
redshift whenever a secure one is available, and otherwise the
photometric redshift measured with \texttt{ZPHOT}
\citep{fontana2000}; the accuracy of the latter is quantified in
Section~\ref{sec:redshifts}.

\subsection{Redshift accuracy and adopted redshifts}
\label{sec:redshifts}

The ASTRODEEP-JWST catalogs compile spectroscopic redshifts drawn
from the literature and matched to the photometric catalogs within
$0\farcs3$, retaining only estimates flagged as robust by the
original authors \citep{merlin24}. We adopt these spectroscopic
redshifts where available and photometric redshifts otherwise, and
we compute all redshift-dependent quantities self-consistently at
the adopted redshift. This includes the SED fits from which
stellar masses and rest-frame $UVJ$ colors are derived, the
assignment of the NIRCam filter closest to rest-frame $1\,\mu$m,
and the angular-diameter distance used to convert measured
half-light radii into physical units. 

\citet{merlin24} validate the ASTRODEEP-JWST photometric
redshifts against $16{,}666$ secure spectroscopic redshifts,
reporting $\sigma_{\rm NMAD} = 0.031$ and an outlier fraction of
$6.3\%$ for all six fields combined, where outliers satisfy
$|z_{\rm phot}-z_{\rm spec}|/(1+z_{\rm spec}) > 0.15$ and
$\sigma_{\rm NMAD}$ is evaluated on the remaining sources. The
accuracy varies from field to field, with the largest outlier
fractions found in ABELL2744 and NGDEEP, neither of which is used
here. For the three fields relevant to this work, and for the
\texttt{ZPHOT} run adopted here, their Table E.1 gives
$\sigma_{\rm NMAD} = 0.036$ with an outlier fraction of $8.0\%$
for EGS/CEERS ($N=3186$), $\sigma_{\rm NMAD} = 0.035$ and $6.7\%$
for GOODS-North ($N=1848$), and $\sigma_{\rm NMAD} = 0.030$ and
$5.8\%$ for GOODS-South ($N=2021$).

\subsection{Physical properties} \label{sec:sed}

The physical properties of our sample, including stellar masses,
star-formation rates (SFRs), and rest-frame colors, are derived
from spectral energy distribution (SED) fitting with \texttt{EAZY}
\citep{brammer08}. \texttt{EAZY} fits the multi-band photometry
of a galaxy to a set of rest-frame galaxy templates and determines
the best-fitting combination, from which the physical properties
(e.g., SFR, stellar mass, dust content) are estimated. The
templates used in our study are the latest standard templates
(\texttt{tweak\_fsps\_QSF\_12\_v3}) and their linear combinations.
The fits are performed at the adopted redshift of each galaxy
(Section~\ref{sec:redshifts}), held fixed, so that galaxies with
secure spectroscopic redshifts have their stellar masses and
rest-frame colors computed at the spectroscopic value rather than
the photometric one.

\section{Sample Selection} \label{sec:sample}

\begin{deluxetable*}{c | c | c | c | c | c | c | c}
\tablecaption{Number distribution of galaxies (star-forming/quiescent) in stellar mass bins (final sample)\label{tab:sample}}
\tablehead{
Redshift & Filter 
& $10^{8}$--$10^{9} M_{\odot}$ 
& $10^{9}$--$10^{9.5} M_{\odot}$ 
& $10^{9.5}$--$10^{10} M_{\odot}$ 
& $10^{10}$--$10^{10.5} M_{\odot}$ 
& $10^{10.5}$--$10^{11.5} M_{\odot}$ 
& $>10^{11.5} M_{\odot}$
}
\startdata
$0<z\leq0.3$ & F115W & 102 / 28 & 23 / 1 & 23 / 1 & 11 / 1 & 2 / 3 & 0 / 0 \\
\hline
$0.3<z\leq0.7$ & F150W & 1268 / 252 & 255 / 42 & 128 / 31 & 83 / 27 & 37 / 71 & 1 / 0 \\
\hline
$0.7<z\leq1.3$ & F200W & 4045 / 282 & 938 / 73 & 459 / 43 & 226 / 61 & 132 / 161 & 0 / 6 \\
\hline
$1.3<z\leq2.2$ & F277W & 7395 / 138 & 1631 / 33 & 826 / 22 & 356 / 28 & 181 / 116 & 2 / 0 \\
\hline
$2.2<z\leq3$ & F356W & 5359 / 23 & 1172 / 6 & 497 / 5 & 177 / 8 & 111 / 28 & 2 / 1 \\
\hline
$3<z\leq4$ & F444W & 3313 / 5 & 1083 / 0 & 518 / 0 & 165 / 6 & 48 / 12 & 1 / 0 \\
\enddata
\end{deluxetable*}

The sample of galaxies used in this work is chosen to be brighter than 28 AB mag in the reddest filter F444W and complete to stellar-mass $\log_{10}(M_{\star}/M_{\odot})\sim 8.0$ over the redshift range $0\leq z \leq 4$. We used the \texttt{class\_starSE} parameter from the ASTRODEEP-JWST photometric catalogs to remove sources likely to be stars that may have been misclassified as galaxies.

Galaxies are often separated into star-forming and quiescent using the rest-frame $U-V$ and $V-J$ colors (e.g., \citealt{williams09,whitaker11}). These colors are frequently interpreted as indicators of the age and dust content of a stellar population, respectively. We adopt the redshift-dependent color-color criteria developed by \cite{whitaker11} to identify quiescent galaxies. These criteria are motivated by the observed distribution of galaxies in color-color space as a function of redshift. 

Although quiescent galaxies can also be selected using fixed or redshift-dependent specific SFR (sSFR) thresholds (e.g., \citealt{speagle14,donnari19,leja22,tacchella22}), sSFR estimates for photometric samples are highly model-dependent and sensitive to SED assumptions, particularly for low-SFR systems \citep[e.g.,][]{conroy13, pacifici23}. We therefore adopt the UVJ technique, which is more empirical and largely insensitive to SED modeling choices. We verify that our main size–mass conclusions are unchanged when quiescent galaxies are selected using a specific sSFR threshold rather than the UVJ criterion.

\vspace{-1.9mm}

\subsection{Rest-frame Color Coverage}
\label{sec:uvj_coverage}

Because the UVJ classification relies on rest-frame colors interpolated from
the observed SED, we summarize below the redshift
ranges over which the rest-frame $U$ ($\lambda_{\rm rest}\simeq0.365\,\mu$m),
$V$ ($0.55\,\mu$m), and $J$ ($1.25\,\mu$m) bands fall inside the observed
photometric baseline of the ASTRODEEP-JWST catalogs
\citep[16 bands from ACS F435W to NIRCam F444W;][]{merlin24}. Rest-frame $V$
is bracketed by observed photometry at all redshifts considered here.
Rest-frame $U$ is bracketed for $z\gtrsim0.1$ in the JADES fields, where ACS
F435W is available, but only for $z\gtrsim0.45$ in CEERS, whose bluest band is
ACS F606W. Rest-frame $J$ shifts beyond the red edge of F444W
($\lambda\simeq5\,\mu$m) at $z\simeq3.0$, so the $V-J$ color is extrapolated by
the EAZY templates in our highest redshift bin, $3<z\le4$.

The affected samples are small. 

\section{Methods: Morphological Fitting using \texttt{GALFIT}}\label{sec:methods}

We used \texttt{GALFIT} version 3.0.5 \citep{peng02,peng10} to fit a single S\'ersic light profile \citep{sersic68} to each galaxy in our sample. The software extends the one-dimensional S\'ersic profile to two-dimensional space for direct fitting of galaxy images by convolving the galaxy surface brightness profile with a point spread function (PSF) profile. The resulting best-fit parameters of \texttt{GALFIT} comprise the centroid coordinates, total magnitude, effective or half-light radius along the semi-major axis ($R_e$), S\'ersic index ($n$), axis ratio ($q$), and position angle ($\theta$) of the fitted object. For single-Sérsic profiles, \texttt{GALFIT}'s $\chi^2$ minimization is robust when initialized with parameter estimates measured directly from the data, as implemented here. We do not apply any selection based on the final reduced $\chi^2$ value, which is used internally by \texttt{GALFIT} to determine convergence. 

Point spread functions were generated with \texttt{STPSF}
\citep[formerly \texttt{WebbPSF};][]{perrin12,perrin14}, using the nominal
optical path difference maps for each NIRCam filter. Models were computed on an
oversampled grid, rebinned to the $0\farcs03$\,pix$^{-1}$ mosaic scale of the
CEERS and JADES data products, and normalized to unit total flux. A single PSF
model per filter and field was used for all GALFIT runs. Table~\ref{tab:psf}
lists the resulting FWHM in each of the six filters used in this work, measured
directly from the rendered PSF images.

\begin{deluxetable}{lccc}
\tablecaption{Model PSF FWHM for the filters used in this
work.\label{tab:psf}}
\tablehead{
\colhead{Redshift bin} & \colhead{Filter} &
\colhead{FWHM (pix)} & \colhead{FWHM (arcsec)}
}
\startdata
$0<z\le0.3$   & F115W & 1.19 & 0.036 \\
$0.3<z\le0.7$ & F150W & 1.55 & 0.047 \\
$0.7<z\le1.3$ & F200W & 2.27 & 0.068 \\
$1.3<z\le2.2$ & F277W & 3.05 & 0.092 \\
$2.2<z\le3.0$ & F356W & 3.91 & 0.117 \\
$3.0<z\le4.0$ & F444W & 4.86 & 0.146 \\
\enddata
\tablecomments{FWHM measured from \texttt{STPSF} models rendered on the
$0\farcs03$\,pix$^{-1}$ mosaic grid. Values are used to define the
$R_{\rm e}>0.5\times$FWHM resolution criterion of
Section~\ref{sec:sample_refine}. The FWHM is identical in CEERS and JADES,
since both use the same pixel scale and the same instrument configuration.}
\end{deluxetable}

We used the ASTRODEEP-JWST photometric catalogs to initialize the fit parameters. During fitting, we constrained parameters to remain within physically reasonable bounds: the centroid was allowed to vary within 5 pixels of the input position, the Sérsic index was limited to $0.2 \leq n \leq 8.0$, the effective radius to $0.3 \leq R_e \leq 400$ pixels, the axis ratio to $0.001 \leq q \leq 1$, and the total magnitude to within 3 mag of the input estimate. Empirical uncertainties on the recovered parameters are derived from injection--recovery simulations (Section~\ref{sec:injrec}) and adopted throughout.

It is crucial to measure morphological parameters at the same rest-frame wavelength across the redshift range of interest. We ran \texttt{GALFIT} in NIRCam broad-band filters that best sample the $1\,\mu$m stellar emission peak of galaxy spectral energy distribution (SED).

Sampling around the rest-frame $1\,\mu$m provides the best proximity to the stellar mass distribution (e.g., half-mass radius; \citealt{suess19a, miller23}) of galaxies. It is also the longest wavelength where we can still measure galaxy morphology with the NIRCam imaging over the redshift range considered here. 

\subsection{Sample Refinement and Attrition}
\label{sec:sample_refine}

We remove from the fitting sample three classes of objects: sources for which
GALFIT returns a flag in $\{1,2\}$ (the fit did not converge, or one or more
parameters ran into a constraint boundary); sources with large relative size
uncertainties, $\sigma_{R_{\rm e}}/R_{\rm e}>0.5$; and unresolved sources, whose
best-fit $R_{\rm e}$ falls below half the PSF FWHM of the filter used in that
redshift bin.

\section{Mock Injection--Recovery Tests}
\label{sec:injrec}

Low-mass quiescent galaxies are the faintest and most compact objects in our
sample, so their measured sizes are the most vulnerable to systematic effects.
To test whether the flat low-mass quiescent slope and its weak redshift
evolution could be produced by such effects rather than being intrinsic, we
carried out injection--recovery simulations following \citet{mcgrath26}.

\subsection{Method}
\label{sec:mock_method}

We generated $10{,}000$ mock single-S\'ersic galaxies spanning the parameter
range of our sample ($20 \le m \le 28.5$~AB, $0.5 \le n \le 8$,
$0\farcs05 \le R_e \le 1\farcs0$, $0.1 \le q \le 1$), convolved them with the
same 
PSF used in our fits, and injected them into blank regions of
the real CEERS F200W mosaic so that they carry the true background and noise
properties of the data. We then refit them with the identical GALFIT setup and
quality cuts applied to the science sample (Section~\ref{sec:methods}), which
leaves $6{,}352$ recovered mocks with reliable fits. 

Because GALFIT reports formal uncertainties that are known to be underestimated
\citep{haussler07}, we use these simulations to assign an empirical uncertainty
to each observed galaxy. Following \citet{vdw12} and \citet{mcgrath26},
we match each galaxy to its $100$ nearest neighbors among the recovered mocks
in the normalized $(m, \log n, \log R_e)$ space and take half the $16$th to
$84$th percentile spread of their recovered minus input residuals as the
$1\sigma$ error.

\subsection{Results}
\label{sec:mock_results}

\begin{figure}
\centering
\plotone{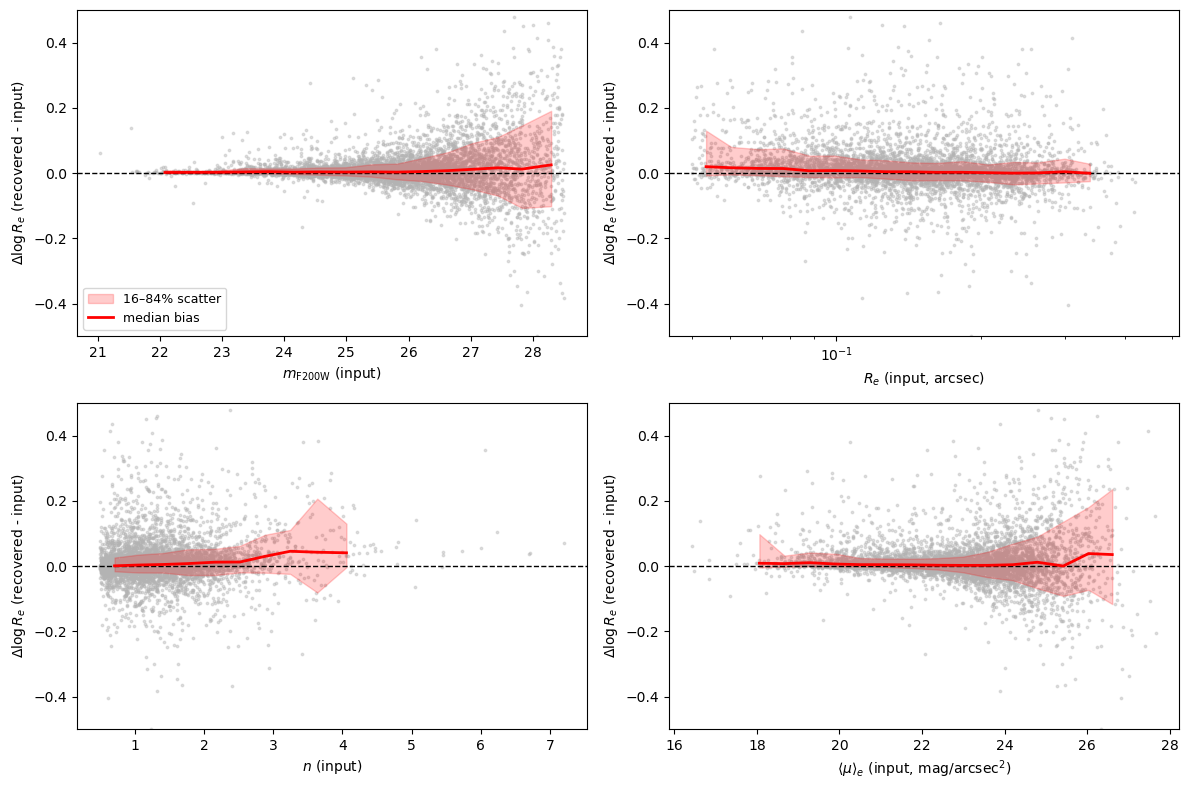} 
\caption{Difference between recovered and input $\log R_e$ for the injected
mock galaxies, shown as a function of input magnitude, effective radius,
S\'ersic index, and mean effective surface brightness. Red points show binned medians. The median offset is consistent
with zero except for a mild overestimate ($\sim +0.04$~dex) at the highest
S\'ersic indices, while the scatter increases toward faint magnitudes and low
surface brightness.}
\label{fig:mock_recovery}
\end{figure}

Recovered sizes show no significant median bias across the magnitude and size
range of our sample. The only systematic trend is a mild overestimate of
approximately $+0.04$~dex at the highest S\'ersic indices, which reflects the
well-known degeneracy between $n$ and $R_e$. The random scatter grows toward
faint magnitudes and low surface brightness, as expected
(Figure~\ref{fig:mock_recovery}).

\begin{figure}
\centering
\plotone{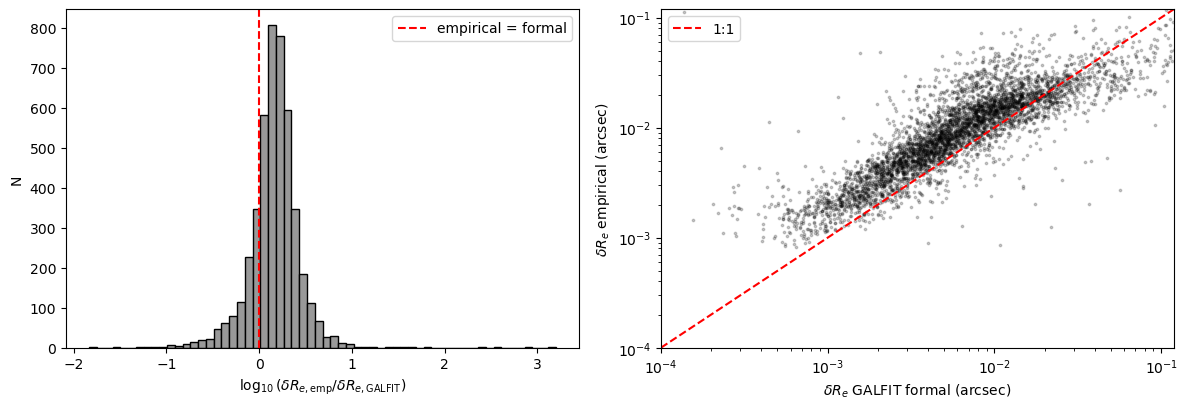} 
\caption{Comparison of the empirical size uncertainties derived from the
injection--recovery simulations with the formal uncertainties reported by
GALFIT. Left: distribution of the logarithmic ratio of the two. Right: the
empirical errors plotted against the formal errors, with the one-to-one
relation shown. The empirical errors are larger for $80\%$ of galaxies, with a
median ratio of $1.5$.}
\label{fig:mock_errors}
\end{figure}

The median empirical uncertainties are $0.028$~dex in $\log R_e$, $0.072$~dex
in $\log n$, and $0.057$~mag in $m$. These exceed the formal GALFIT errors for
$80\%$ of galaxies, with a median ratio of $1.5$
(Figure~\ref{fig:mock_errors}). This ratio is modest compared to the factor of
a few typically quoted in the literature, which we attribute to the correlated
pixel noise of the drizzled mosaics inflating the error arrays that set the
formal GALFIT uncertainties. We adopt the empirical uncertainties throughout
our size--mass fits (Section~\ref{sec:methods}).

\section{Results}\label{sec:results}

\subsection{Galaxy Size–Stellar Mass Relation}

\subsubsection{Star-forming galaxies}  

\begin{figure*}[ht!]
\plotone{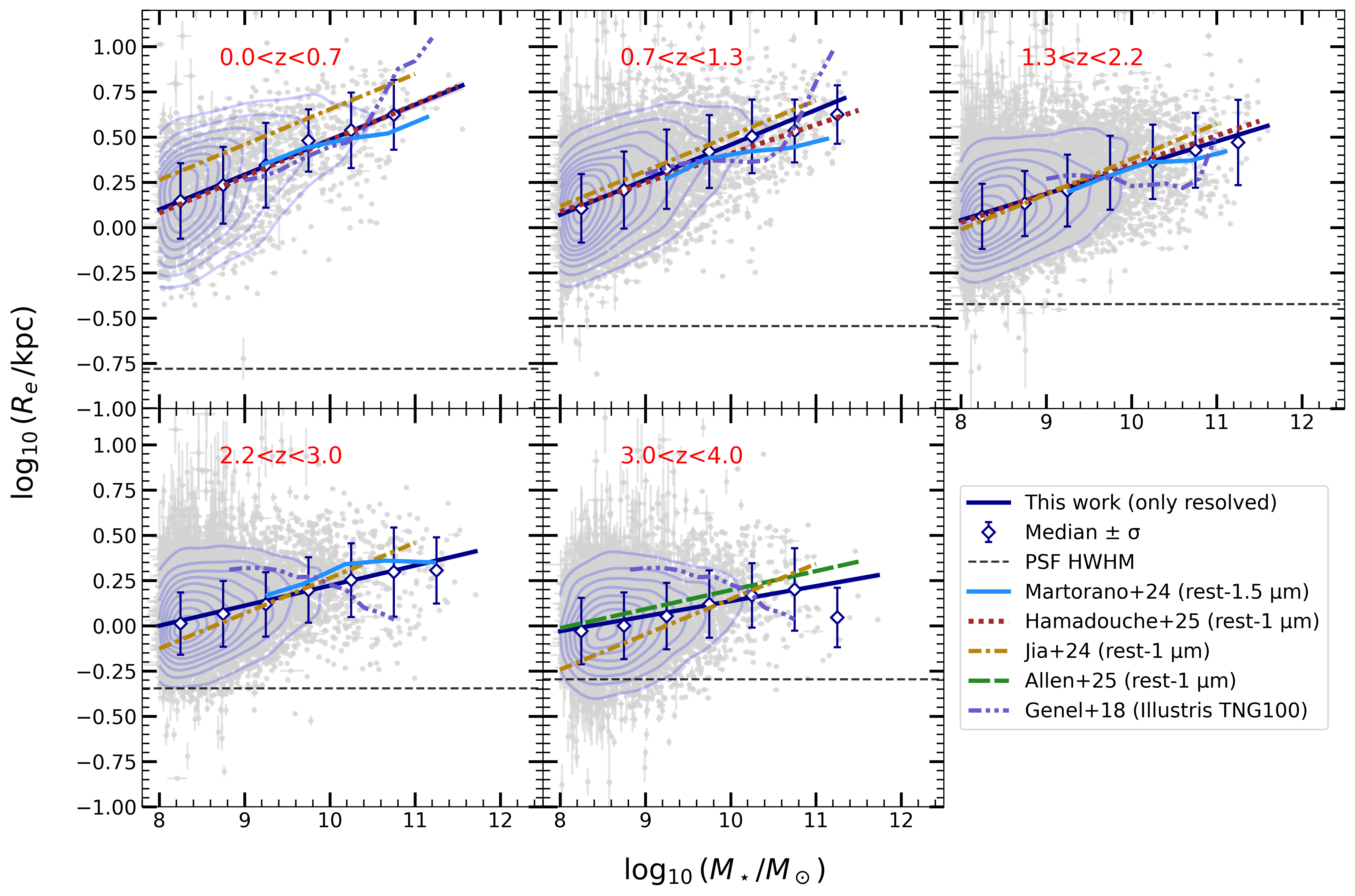}
\caption{\small Size–mass relations of star-forming galaxies across five redshift bins from \(z=0\) to \(z=4\). Each panel shows individual galaxies (gray points), overlaid with density contours (purple) based on a kernel density estimate (KDE) of the full sample in that bin. The dark blue solid line corresponds to the best-fit relation from our work and the dark blue diamonds show the median \(R_e\) in stellar-mass bins, with vertical error bars representing the standard deviation. The black horizontal dashed line marks the PSF HWHM (i.e., half width at half maximum) limit of the filter that is closest to rest-frame $1\,\mu m$ at the highest redshift of each bin. The background scatter points, density contours, and median sizes are shown for the entire sample, which includes unresolved sources. The best-fit size–mass relations, however, are derived using only the final sample (i.e., excluding galaxies with $R_e < 0.5\times$PSF FWHM). We compare these relations to previous literature fits to star-forming galaxies \citep{martorano24,allen25,jia24,hamadouche25}. Our slopes and normalizations are in agreement with previous literature results.}
\label{fig:spl_smr_sfg}
\end{figure*}

In Figure~\ref{fig:spl_smr_sfg}, we present the size--mass distributions and best-fitting relations for star-forming galaxies over the redshift range $0 \leq z \leq 4$.

Following earlier studies \citep{vdw14a, mowla19, nedkova21}, to quantitatively characterize the size--mass relation, we model the distribution of galaxy sizes at fixed stellar mass as a log-normal distribution, $N(\log R_e, \sigma_{\log R_e})$, where $\log R_e$ represents the mean relation and $\sigma_{\log R_e}$ denotes the intrinsic scatter, assumed to be independent of stellar mass. The mean relation is parameterized as a single power law,
\begin{equation}\label{spl}
    R_e(M_\star) = R_p \left( \frac{M_\star}{5 \times 10^{10} M_\odot} \right)^{\alpha},
\end{equation}
where $R_p$ is the effective radius at the pivot mass of $5 \times 10^{10} M_\odot$ (i.e., the intercept or normalization), and $\alpha$ is the logarithmic slope.

We determine the posterior distributions of $R_p$, $\alpha$, and $\sigma_{\log R_e}$ in each redshift bin using a Markov Chain Monte Carlo (MCMC) approach implemented with \texttt{emcee} \citep{emcee_foreman13}. The likelihood function explicitly incorporates measurement uncertainties, empirical errors from Section~\ref{sec:injrec}, on individual galaxy sizes and includes an intrinsic scatter term that is added in quadrature. 
The best-fitting parameters are taken as the median of the marginalized posterior distributions, with uncertainties derived from the 16th and 84th percentiles.

From Figure~\ref{fig:spl_smr_sfg} and the best-fitting parameters listed in
Table~\ref{tab:sfg_fits}, we find that the normalization of the star-forming
size--mass relation decreases steadily with increasing redshift, indicating
systematically smaller galaxy sizes at earlier cosmic times. Specifically,
the intercept $\log_{10}(R_p/\mathrm{kpc})$ declines from $\simeq 0.62$ at
$z_{\rm median}\approx0.5$ to $\simeq 0.19$ at $z_{\rm median}\approx3.4$.

The slope of the relation also exhibits an evolution with
redshift, increasing from $\alpha \simeq 0.1$ at
$z_{\rm median}\approx3.4$ to $\alpha \simeq 0.2$ at
$z_{\rm median}\approx0.5$. This change indicates that the mass dependence of
galaxy sizes becomes progressively stronger toward lower redshift.

The intrinsic scatter remains within a narrow range of
$\sigma_{\log_{10} R_e} \simeq 0.17$--0.22 dex across $0 \leq z \leq 4$.
At the highest redshifts ($z_{\rm median}\approx3.4$), the intrinsic scatter is
$\sim0.17$ dex, increasing modestly to $\sim0.22$ dex at
$z_{\rm median}\approx0.5$. These trends are consistent with recent
\textit{JWST}-based measurements of star-forming galaxies
\citep[e.g.,][]{martorano24, allen25, jia24, hamadouche25}.

\begin{deluxetable*}{lccc}
\tablecaption{Best-fit Size--Mass Relation Parameters of Star-Forming Galaxies (single power law model)\label{tab:sfg_fits}}
\tablehead{
\colhead{Redshift} & \colhead{$\alpha$} & \colhead{$\log_{10}(R_{\rm p}/\mathrm{kpc})$} & \colhead{$\sigma_{\log_{10} R_{\rm e}}$}
}
\startdata
$0.0\leq z<0.7$ & $0.193_{-0.008}^{+0.008}$ & $0.619_{-0.015}^{+0.016}$ & $0.220_{-0.004}^{+0.004}$ \\
$0.7\leq z<1.3$ & $0.193_{-0.004}^{+0.004}$ & $0.592_{-0.008}^{+0.008}$ & $0.206_{-0.002}^{+0.002}$ \\
$1.3\leq z<2.2$ & $0.145_{-0.003}^{+0.003}$ & $0.432_{-0.006}^{+0.006}$ & $0.191_{-0.001}^{+0.001}$ \\
$2.2\leq z<3.0$ & $0.111_{-0.004}^{+0.004}$ & $0.299_{-0.007}^{+0.007}$ & $0.178_{-0.002}^{+0.002}$ \\
$3.0\leq z\leq4.0$ & $0.083_{-0.004}^{+0.004}$ & $0.194_{-0.008}^{+0.008}$ & $0.170_{-0.002}^{+0.002}$ \\
\enddata
\end{deluxetable*}

\subsubsection{Quiescent galaxies} 

\begin{figure*}[ht!]
\plotone{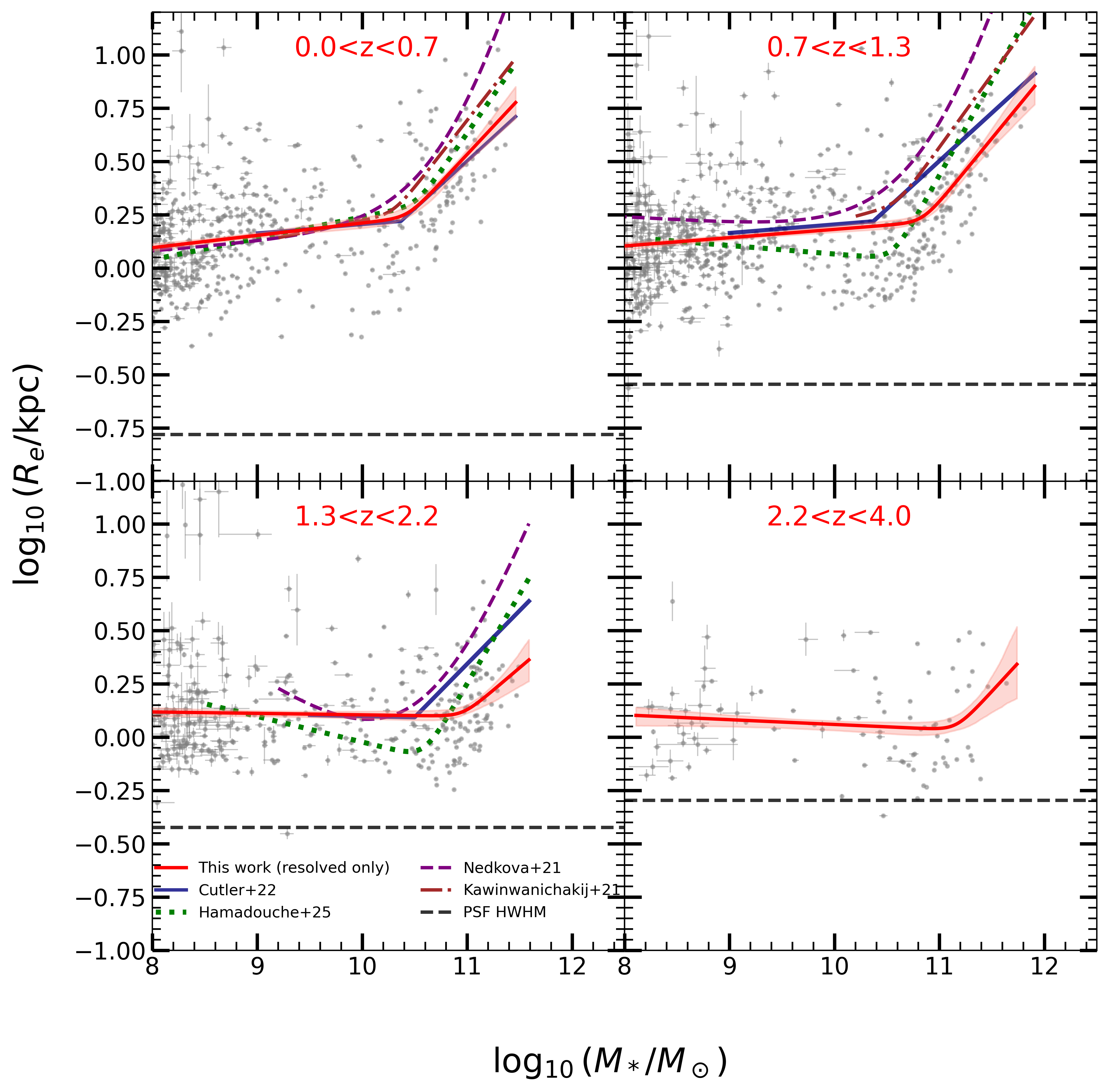}
\caption{\small 
Quiescent galaxy size–mass relations. Gray dots
indicate the sizes of individual galaxies, measured in the filter that is closest to rest-frame $1\,\mu$m. The best-fitting smoothly broken power law is shown in solid red and the $1\sigma$ level that includes 68 percent of all models is indicated by the shaded region. Quiescent galaxies with sizes less than the PSF HWHM at the highest redshift of each panel are excluded from the fit. We compare the smoothly broken power-law fits to previous literature results \citep{kawinwanichakij21, nedkova21, hamadouche25}. Our trends for the quiescent galaxy distribution are in good agreement with previous literature results, albeit with lower normalizations consistent with rest-frame near-IR sizes being smaller than rest-frame optical sizes. 
}
\label{fig:sbpl_smr_qg}
\end{figure*}

In Figure~\ref{fig:sbpl_smr_qg}, we present the size--mass distributions and best-fitting relations for quiescent galaxies from $z=4$ to $z=0$.

To improve the statistical robustness of our analysis, we first rebin the quiescent galaxy sample from six narrow redshift intervals into four broader bins:
\(0.0\leq z \leq 0.7\), \(0.7<z\leq 1.3\), \(1.3<z\leq2.2\), and \(2.2<z\leq4.0\).
This increases the number of galaxies per bin, particularly at the high-redshift end where quiescent systems are rarer, allowing for more reliable constraints on the size–mass relation.

To better capture the observed size–mass distribution of quiescent galaxies and to facilitate meaningful comparisons with prior studies, we fit a smoothly broken power-law function over the entire stellar-mass range,
\begin{equation}\label{sbpl}
R_e(M_{\star}) = R_p \left( \frac{M_{\star}}{M_p} \right)^{\alpha} 
\left[ \frac{1}{2} \left\{ 1 + \left( \frac{M_{\star}}{M_p} \right)^{\delta} \right\} \right]^{(\beta - \alpha)/\delta},
\end{equation}
where $M_p$ is the pivot stellar mass at which the slope changes, $R_p$ is the radius at the pivot mass, $\alpha$ is the low-mass slope ($M_{\star} < M_p$), $\beta$ is the high-mass slope ($M_{\star} > M_p$), and $\delta$ controls the sharpness of the transition. Following \citet{mowla19a}, we adopt $\delta = 6$ to reduce degeneracy with the slopes and require $\alpha < \beta$. As in the star-forming case, we assume that $\sigma_{\log R_e}$ is constant with $M_\star$. The smoothly broken power-law form reduces to a single power law when $\beta = \alpha$.

In Figure~\ref{fig:sbpl_smr_qg}, a flattening of the low-mass slope is evident, consistent with previous work over similar redshift ranges
\citep[e.g.,][]{vdw14a, nedkova21, kawinwanichakij21, cutler22, martorano24, hamadouche25}. The corresponding best-fit parameters are reported in Table~\ref{tab:qg_sbpl}. While the smoothly broken power-law provides a good global description of the full quiescent population, its parameters are influenced by two important considerations. Technically, the inferred low-mass slope is partially driven by the presence of compact, high-mass quiescent galaxies, which exerts leverage on the fit and biases the low-mass behavior. Physically, numerous studies suggest that low-mass and high-mass quiescent galaxies follow different quenching pathways: environmental or feedback-driven at low masses, versus mass quenching and merger-driven growth at high masses \citep[e.g.,][]{cutler24, hamadouche25}. This implies that a single unified functional form may obscure these distinct evolutionary tracks.

\begin{figure*}[ht!]
\plotone{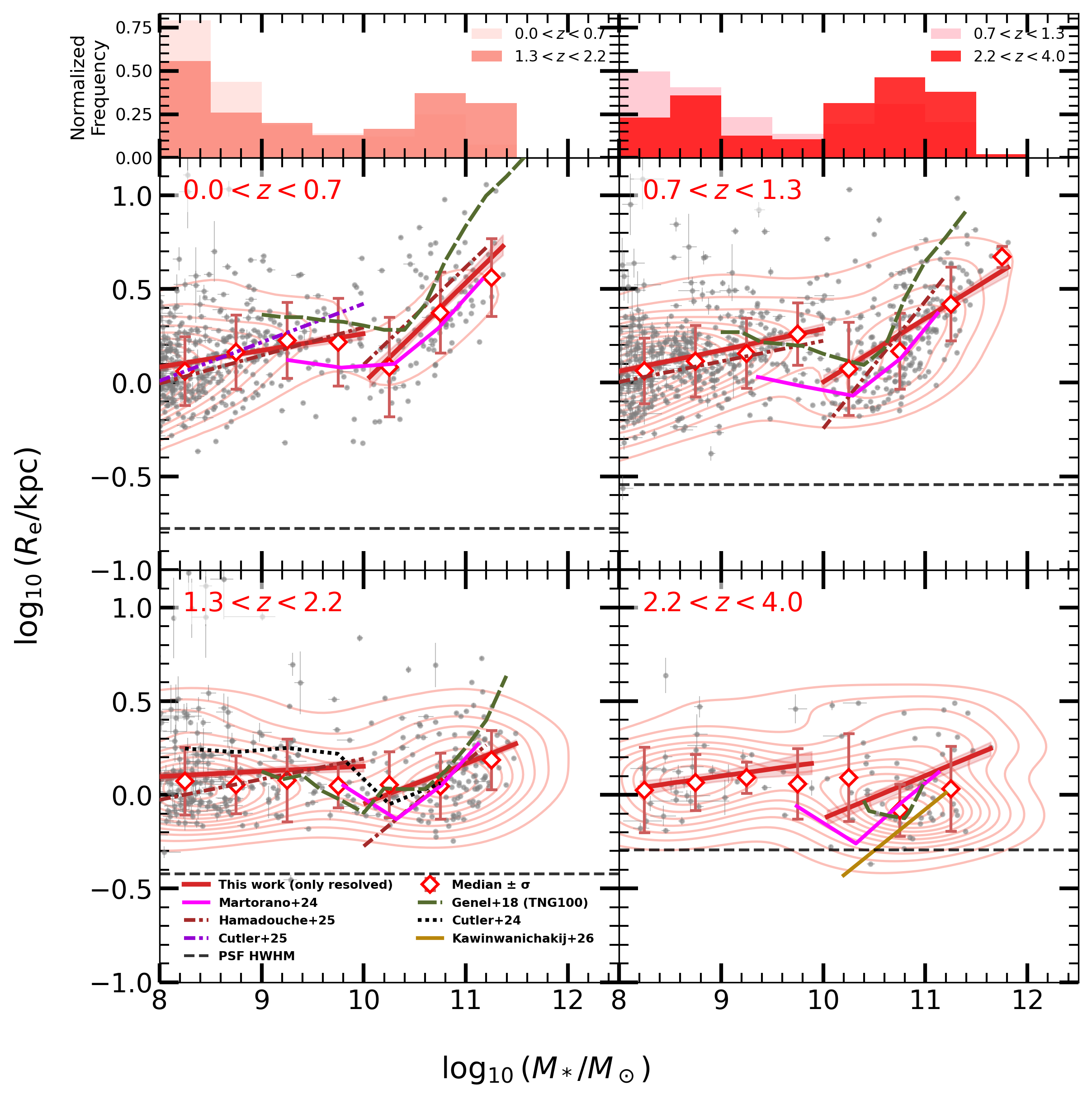}
\caption{\small Quiescent galaxy size–mass relations. Single power-law fits separately to low-mass and high-mass quiescent galaxy subsamples are denoted by red solid lines and $1\sigma$ levels that include 68 per cent of all models are indicated by shaded regions. The red diamonds denote $3\sigma$-clipped median sizes with $1\sigma$ error bars. Faint red contours indicate the size distribution of quiescent galaxies at $0 \leq z \leq 4$, measured in the filter closest to rest-frame $1\,\mu$m, with gray points denoting the individual sizes. The background scatter points, density contours, and median size measurements are shown for the entire sample, which includes unresolved sources. The best-fit size–mass relations, however, are derived using only the final sample (i.e., excluding galaxies with $R_e < 0.5\times$PSF FWHM). In all the panels, we 
compare to previous literature fits to high-mass \citep{martorano24,kawinwanichakij26} and low-mass \citep{hamadouche25,cutler24,cutler25} quiescent galaxies and find them to be broadly consistent. The stellar mass histograms on the top show minima around $\log_{10}(M_{\star}/M_{\odot})\sim 10$ at which we divide the sample into low-mass and high-mass subsamples.}
\label{fig:spl_smr_qg}
\end{figure*}

Motivated by this, we fit separate single power laws to low-mass and high-mass subsamples of the quiescent galaxies, split at $\log_{10}(M_{\star}/M_{\odot}) = 10$. This dividing mass is chosen empirically based on the observed distribution of quiescent galaxies in the size--mass plane. As shown by the density contours in Figure~\ref{fig:spl_smr_qg}, the number density of quiescent galaxies reaches a local minimum near $M_{\star} \approx 10^{10}\,M_{\odot}$, producing a clear valley that separates the low-mass and high-mass populations. Adopting this split, therefore, reflects a natural transition in the data and avoids fitting across a sparsely populated region that could otherwise bias the inferred slopes. 

The resulting relations are shown in Figure~\ref{fig:spl_smr_qg}, 
and the corresponding parameters are reported in Table~\ref{tab:qg_split}. In all four redshift bins, the low-mass size–mass relation is noticeably shallower than the high-mass relation. The high-mass slopes agree well with previous measurements of massive quiescent galaxies \citep[e.g.,][]{martorano24, kawinwanichakij26}, while the low-mass slopes and lower normalizations are consistent with recent JWST results for low-mass quiescent systems \citep{hamadouche25} and with the expectation that rest-frame near-IR sizes are smaller than rest-frame optical sizes \citep{suess22,martorano24}.

\begin{figure*}[ht!]
\includegraphics[width=0.5\linewidth]{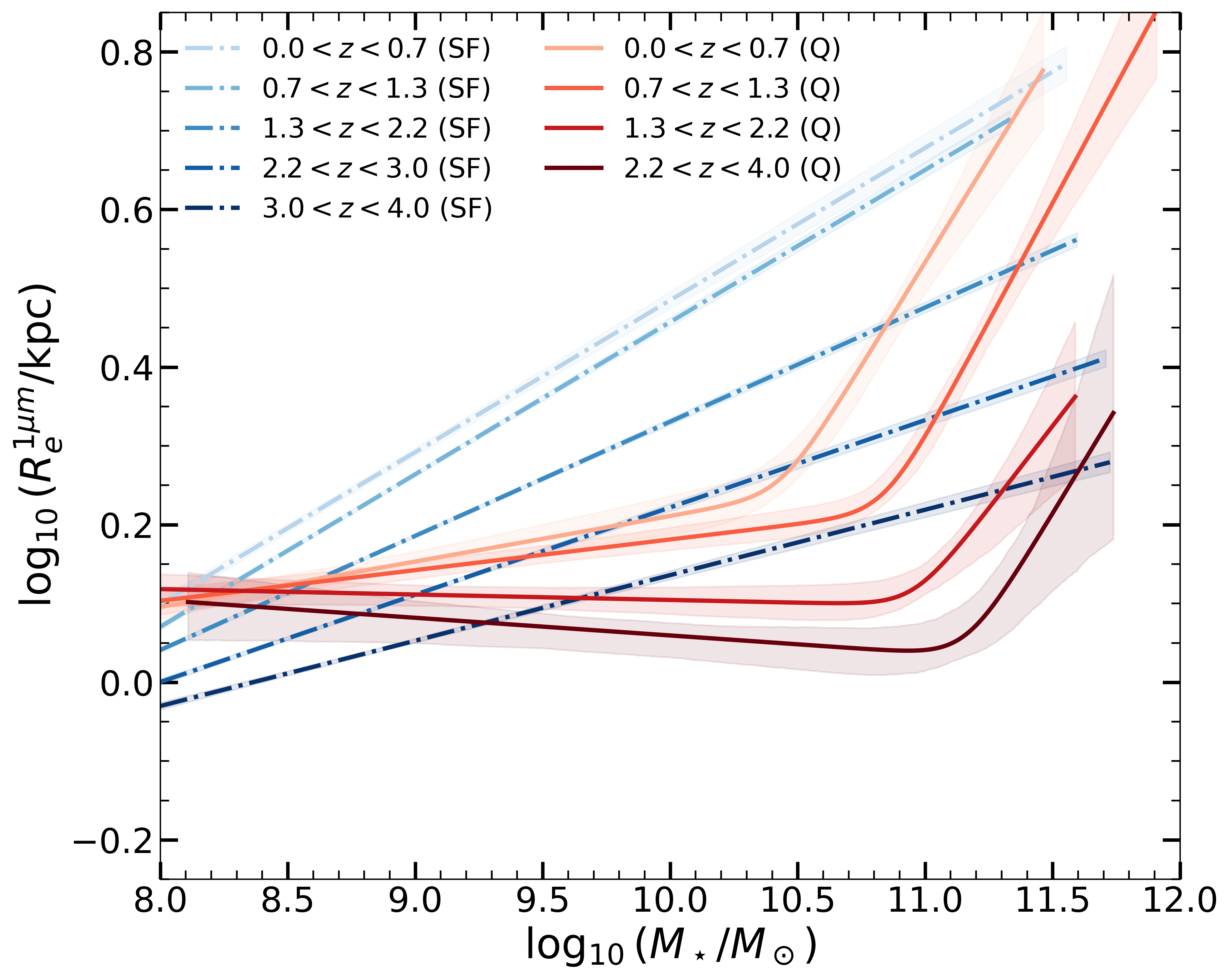}
\includegraphics[width=0.5\linewidth]{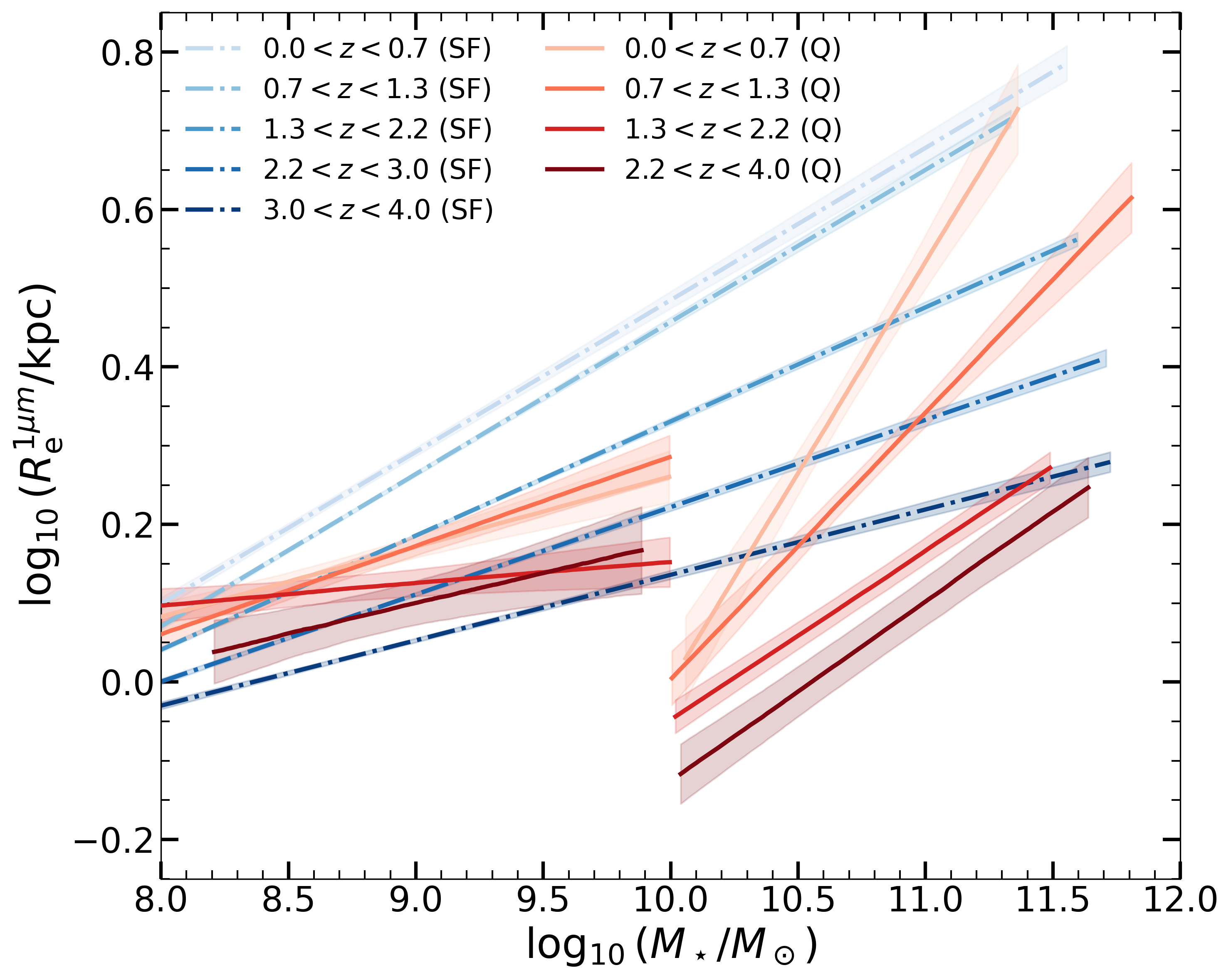}
\caption{\small The evolution of the stellar mass–size relation. The left panel shows the best-fitting smoothly broken power-law models for quiescent galaxies in four redshift bins, while the right panel compares the best-fitting star-forming (dashed blue) and quiescent (solid red) relations. The $1\sigma$ confidence regions for each model are shown as shaded bands, with color intensity indicating redshift.}
\label{fig:smr_sfqg_sbpl}
\end{figure*}

\begin{figure*}[hbpt]
\plotone{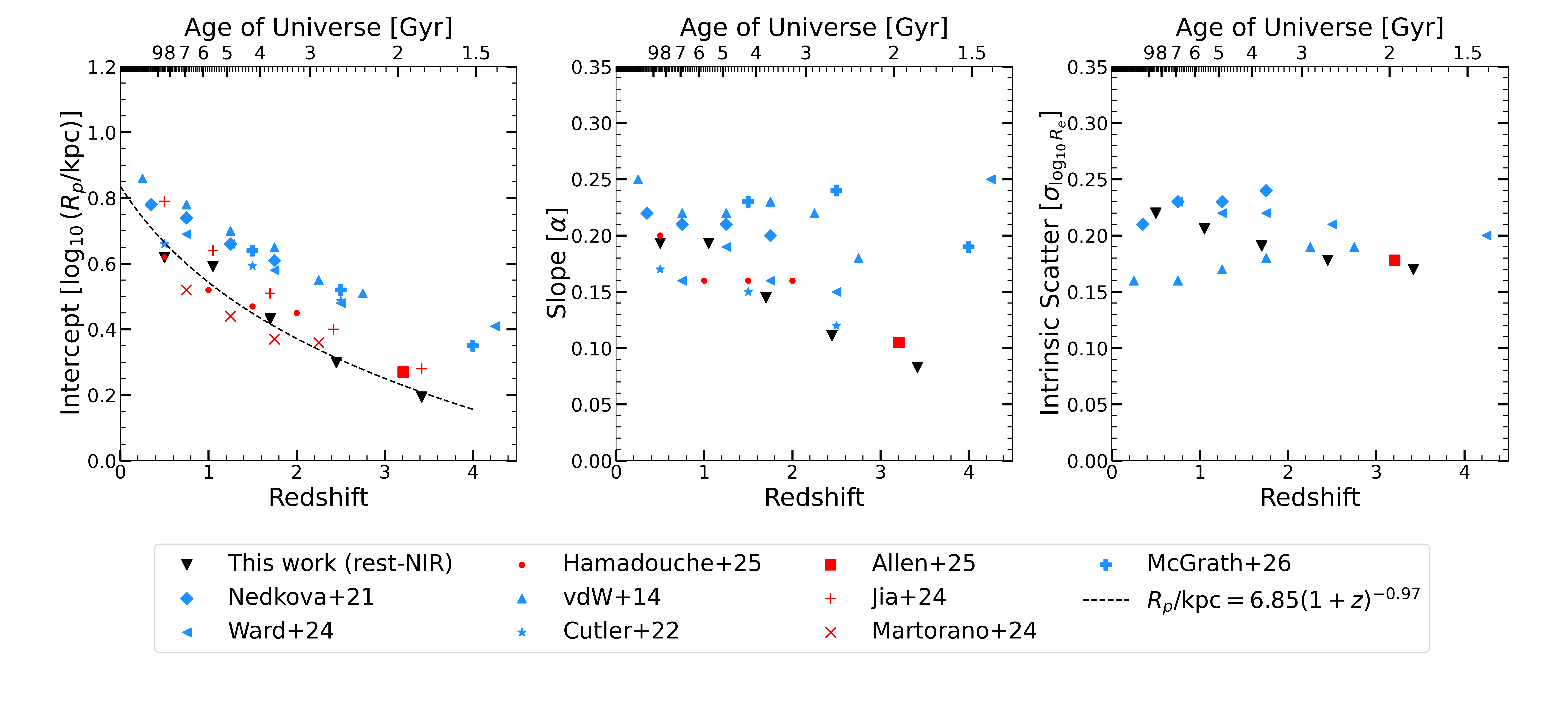}
\caption{
\small
\textbf{Left:} Best-fitting intercepts of the star-forming galaxy size--mass relation,
evaluated at a stellar mass of $5\times10^{10}~M_{\odot}$, as a function of redshift.
\textbf{Middle:} Best-fitting slopes of the size--mass relation.
\textbf{Right:} Intrinsic scatter of the relation. 
Our measurements (black triangles) are compared to recent results from
the literature, including \citet{nedkova21}, \citet{allen25},
\citet{hamadouche25}, \citet{jia24}, \citet{martorano24},
\citet{ward24}, \citet{mcgrath26} and \citet{cutler22}. 
Studies measuring rest-frame optical sizes are marked with blue whereas those measuring rest-frame near-IR sizes are marked with red.
Overall, the star-forming population shows a steady decrease in
normalization (intercept) toward higher redshift, consistent with
galaxies being more compact at earlier times. Both the slope and the
intrinsic scatter of our star-forming size--mass relations exhibit
redshift evolution over the range probed. The black dashed curve in the left
panel shows a power-law fit to the redshift evolution of our intercept given by
$R_{\rm p}/\mathrm{kpc} \approx 6.85(1+z)^{-0.97}$.
}
\label{fig:smr_sfg_z}
\vspace*{0.5cm}
\end{figure*}

\begin{deluxetable*}{lccccc}
\tablecaption{Best-fit Size-Mass Relation Parameters of Quiescent Galaxies (smoothly broken power law model)}\label{tab:qg_sbpl}
\tablehead{\colhead{Redshift} & \colhead{$R_{\rm p}\,[\mathrm{kpc}]$} & \colhead{$\log_{10}(M_{\rm p}/M_\odot)$} & \colhead{$\alpha$} & \colhead{$\beta$} & \colhead{$\sigma_{\log_{10} R_{\rm e}}$}}
\startdata
$0.0\leq z<0.7$ & $1.818_{-0.150}^{+0.202}$ & $10.436_{-0.137}^{+0.165}$ & $0.058_{-0.018}^{+0.018}$ & $0.527_{-0.105}^{+0.147}$ & $0.217_{-0.007}^{+0.008}$ \\
$0.7< z\leq1.3$ & $1.747_{-0.099}^{+0.108}$ & $10.843_{-0.096}^{+0.096}$ & $0.039_{-0.012}^{+0.011}$ & $0.600_{-0.103}^{+0.127}$ & $0.220_{-0.006}^{+0.007}$ \\
$1.3< z\leq2.2$ & $1.316_{-0.080}^{+0.113}$ & $10.958_{-0.170}^{+0.206}$ & $-0.007_{-0.014}^{+0.014}$ & $0.419_{-0.194}^{+0.326}$ & $0.201_{-0.008}^{+0.009}$ \\
$2.2< z\leq 4.0$ & $1.152_{-0.099}^{+0.122}$ & $11.162_{-0.244}^{+0.214}$ & $-0.022_{-0.023}^{+0.023}$ & $0.536_{-0.328}^{+0.580}$ & $0.194_{-0.014}^{+0.016}$ \\
\enddata
\end{deluxetable*}

\begin{deluxetable*}{lcccccccc}
\tablecaption{Best-fit Size-Mass Relation Parameters for Quiescent Galaxies (single power law model)}\label{tab:qg_split}
\tablehead{
\colhead{Redshift} & \multicolumn{3}{c}{Low-mass quiescent $(M_{\star}/M_{\odot}<10^{10})$} & \multicolumn{3}{c}{High-mass quiescent $(M_{\star}/M_{\odot}>10^{10})$}
\\[-2pt]
\colhead{} & \colhead{$\alpha$} & \colhead{$\log_{10}(R_{\rm p}/\mathrm{kpc})$} & \colhead{$\sigma_{\log_{10} R_{\rm e}}$} & \colhead{$\alpha$} & \colhead{$\log_{10}(R_{\rm p}/\mathrm{kpc})$} & \colhead{$\sigma_{\log_{10} R_{\rm e}}$}
}
\startdata
$0.0 \leq z < 0.7$ & $0.089_{-0.021}^{+0.021}$ & $0.322_{-0.045}^{+0.045}$ & $0.207_{-0.008}^{+0.008}$ & $0.538_{-0.075}^{+0.075}$ & $0.373_{-0.024}^{+0.024}$ & $0.240_{-0.016}^{+0.018}$ \\
$0.7 < z \leq 1.3$ & $0.113_{-0.020}^{+0.020}$ & $0.365_{-0.042}^{+0.041}$ & $0.215_{-0.008}^{+0.008}$ & $0.337_{-0.039}^{+0.039}$ & $0.239_{-0.015}^{+0.015}$ & $0.227_{-0.010}^{+0.011}$ \\
$1.3 < z \leq 2.2$ & $0.026_{-0.017}^{+0.024}$ & $0.169_{-0.037}^{+0.049}$ & $0.212_{-0.012}^{+0.013}$ & $0.214_{-0.010}^{+0.020}$ & $0.102_{-0.016}^{+0.016}$ & $0.196_{-0.011}^{+0.012}$ \\
$2.2 < z \leq 4.0$ & $0.075_{-0.045}^{+0.054}$ & $0.227_{-0.088}^{+0.105}$ & $0.162_{-0.019}^{+0.024}$ & $0.221_{-0.016}^{+0.032}$ & $0.033_{-0.031}^{+0.031}$ & $0.231_{-0.021}^{+0.025}$ \\
\enddata
\end{deluxetable*}

\subsection{Implications for the Low-mass Quiescent Relation}
\label{sec:mock_implications}

The injection--recovery tests of Section~\ref{sec:injrec} indicate that the low-mass quiescent trends are not driven by measurement systematics. Over the magnitude range spanned by our low-mass
quiescent sample ($m \approx 24$--$27$), 
the recovered sizes carry no significant median bias, and the single small
systematic we find ($\sim 0.04$~dex) is an order of magnitude smaller than the
$\sim 0.4$~dex
mass-dependent size offset that would be required to turn the steep high-mass
quiescent relation into the flat low-mass relation we measure
(Table~\ref{tab:qg_split}). A bias of that size and shape is firmly excluded
by our simulations.

The larger random scatter of faint, low-surface-brightness galaxies is captured
by the empirical errors and propagated into the fits, so these galaxies are
appropriately down-weighted rather than biasing the inferred slope. Unresolved
objects are separately removed by the $R_e \ge 0.5\,$FWHM cut
(Section~\ref{sec:methods}). Finally, the same pipeline applied to the same
imaging recovers the steep high-mass quiescent and star-forming relations
expected from the literature (Tables~\ref{tab:sfg_fits} and \ref{tab:qg_split};
Figures~\ref{fig:spl_smr_sfg} and \ref{fig:spl_smr_qg}), so no global size systematic is present.

The same reasoning applies to the weak redshift evolution. Higher-redshift
galaxies are fainter and therefore carry larger empirical errors, but the
median recovery remains unbiased, so a redshift-dependent size systematic
capable of suppressing real evolution is not supported. We therefore conclude
that the flat slope and weak evolution of the low-mass quiescent size--mass
relation are intrinsic rather than artifacts of the size measurements.

\subsection{Robustness of the $2.2 < z \le 4.0$ Quiescent Bin}
\label{sec:widebin}

Our highest-redshift quiescent bin spans $2.2 < z \le 4.0$, over which galaxy
sizes are expected to evolve appreciably. Because quiescent galaxies become
rapidly rarer toward higher redshift, this bin is dominated by its
lower-redshift end: it contains $71$ galaxies at $2.2 < z \le 3.0$ and
only $23$ at $3.0 < z \le 4.0$, with a median redshift of
$z_{\rm med} = 2.8$. The fitted relation should therefore be read as
applying at $z \simeq 2.8$ rather than at the bin center.

We refit the two halves of the bin separately. 
The test does not change our conclusion that the low-mass quiescent size--mass
relation is nearly flat and evolves weakly out to $z \sim 4$. We retain the wide
bin in the main analysis for statistical robustness, and quote its results at
$z_{\rm med} = 2.8$ throughout.

\section{Discussion}\label{sec:discussion}

Above $M_{\star}\sim 10^{10} M_{\odot}$, which is the stellar mass regime that most other studies in the literature have focused on, the quiescent galaxy sequence on the stellar mass–size plane can be easily distinguished from the star-forming galaxy sequence at all redshifts. In this high mass regime, the quiescent galaxy sequence shows a steeper slope than the star-forming population across all redshifts, consistent with previous works. Consequently, at a given stellar mass, high mass quiescent galaxies tend to be smaller in size than their star-forming counterparts, again consistent with the literature. These trends, however, do not hold true for less massive objects.

The stellar mass–size relation of low mass quiescent galaxies appears flat and then steepens for high mass quiescent galaxies, while the star-forming galaxies continue to grow in size as they grow in mass across the entire stellar mass range.

The flattening of the stellar mass–size relation for quiescent galaxies has been shown in previous works (e.g. \citealt{nedkova21, kawinwanichakij21}); however, most of these are low redshift studies ($z\lesssim2$) or are limited to relatively high stellar mass galaxies. In this work, we extend the stellar mass–size relation to include low stellar mass galaxies while also quantitatively exploring its flattening as a function of redshift.

\subsection{Comparison with literature}

\subsubsection{Star-forming galaxies}

Figure~\ref{fig:spl_smr_sfg} compares our rest-frame $1\,\mu$m size--mass relations for star-forming galaxies with recent JWST measurements spanning different fields, mass ranges, fitting methods, and rest-frame wavelengths. Overall, the observational literature is in good agreement with our main result that star-forming galaxies follow a shallow single power-law size--mass relation whose normalization decreases toward higher redshift.

\cite{martorano24} derive rest-frame near-infrared ($\sim1.5\,\mu$m) sizes in COSMOS-Web and PRIMER and find relations that agree with ours over the overlapping mass range. The small offset at $\log(M_\star/M_\odot)<9$ is plausibly due to the sample depth: their sample is effectively limited to higher masses, whereas our deeper CEERS and JADES samples include more low-mass dwarfs, which slightly flattens the relation at the low-mass end. \cite{allen25} also find slopes and normalizations that are very similar to ours at $3<z<4$ when compared at rest-frame $1\,\mu$m. \cite{hamadouche25} likewise recover shallow single power-law relations with only mild redshift evolution, again consistent with our measurements.

\cite{jia24} are also broadly consistent with our results in the sense that we recover a similar overall slope and redshift evolution. However, their sizes are slightly larger than ours at lower redshift, and their inferred slopes are somewhat steeper at higher redshift. We attribute this to methodology rather than to a qualitative physical disagreement, because they fit size as a joint function of stellar mass and redshift across the full sample, whereas we fit each redshift bin independently.

The clearest disagreement in Figure~\ref{fig:spl_smr_sfg} is with the IllustrisTNG100 predictions from \cite{genel18}. Their projected light-weighted main-sequence relations agree reasonably well with ours up to $z\sim1.3$, but at higher redshift they flatten substantially below $M_\star\sim10^{10.6}\,M_\odot$, and at $z\sim3$ their three-dimensional stellar half-mass relation has an overall negative slope. A similar trend can also be seen in other works using IllustrisTNG (see e.g., \citealt{karmakar23,somerville25,hasti25}). This behavior is in tension with our findings over $2.2 < z < 4$. The origin of this discrepancy requires further investigation (e.g., differences in the adopted cosmology or initial mass function, the impact of resolution, and the distinction between projected light-weighted and three-dimensional mass-weighted sizes), which is beyond the scope of this work. 

Finally, in Figure~\ref{fig:smr_sfg_z}, we compare the redshift evolution of our best-fitting intercepts (evaluated at $M_{\star}=5\times 10^{10}~M_{\odot}$), slopes, and intrinsic scatter with both rest-frame optical and rest-frame near-infrared measurements from previous \textit{HST} \citep{vdw14a,nedkova21,cutler22} and \textit{JWST} \citep{ward24,mcgrath26} studies. We find that at a fixed stellar mass, rest-frame optical sizes are systematically larger than rest-frame near-infrared sizes, likely due to dust attenuation and stellar population gradients \citep{martorano24, vdw24, nedkova24a}. While it is difficult to isolate clear evolutionary trends in the slope and intrinsic scatter of the rest-frame optical relations, our rest-frame near-infrared relations exhibit a clear, steady decrease in both slope and intrinsic scatter toward higher redshifts. This accompanies a smoothly declining normalization, which we model with a power-law fit of $R_{\rm p}/\mathrm{kpc} \approx 6.85(1+z)^{-0.97}$.

Overall, we find consistency between our star-forming size–mass relations and those reported in the literature, particularly within the overlapping stellar-mass and redshift ranges.

\subsubsection{Quiescent galaxies}

Figures~\ref{fig:sbpl_smr_qg} and~\ref{fig:spl_smr_qg} compare our quiescent galaxy size--mass relations with recent studies using both smoothly broken and separate low- and high-mass parameterizations. Taken together, these works support the same overall picture found here: quiescent galaxies do not follow a single scale-free relation across the full mass range, with a shallow low-mass branch and a steeper high-mass branch.

\emph{ (I) Smoothly broken power-law comparisons (Figure~\ref{fig:sbpl_smr_qg}).}
\cite{nedkova21} find a broken power-law relation for quiescent galaxies in CANDELS and the Hubble Frontier Fields, and the overall shape agrees well with ours. Their normalization is generally higher, which is expected because their sizes are measured in the rest-frame optical rather than the rest-frame near-infrared. \cite{kawinwanichakij21} similarly find a clear steepening above $\log(M_\star/M_\odot)\sim10.2$--10.6 at $0.2<z<1$, in good agreement with our low-redshift pivot masses and steep high-mass branch. \cite{hamadouche25} also recover a flattened low-mass branch and a steeper high-mass branch, broadly consistent with our smoothly broken relations, though with somewhat higher normalizations than ours, again as expected from wavelength differences and sample definition.

\cite{cutler22} are also in good agreement with our lowest-redshift bin, because at $0<z<1$ their F160W sizes still trace approximately rest-frame $1\,\mu$m. At $1<z<2$, however, F160W probes bluer rest-frame optical light, and their relation lies systematically above our $0.7<z<1.3$ and $1.3<z<2.2$ rest-frame near-infrared relations. We therefore interpret this as an expected wavelength-driven offset rather than a disagreement in the underlying mass dependence. \cite{martorano24} likewise support the same high-level picture of a steeper massive quiescent sequence and smaller rest-frame near-infrared sizes relative to rest-frame optical measurements.

\emph{(II) Separate low- and high-mass fits (Figure~\ref{fig:spl_smr_qg}).}
\cite{hamadouche25} find that low-mass quiescent galaxies have nearly redshift-independent median sizes, which agrees well with ours. Our relations extend the same behavior to still lower stellar masses. At the same time, their low-mass intercepts are somewhat larger than ours, and their low-mass slopes are slightly steeper, whereas their high-mass slopes and intercepts agree well with ours over the overlapping redshift range. \cite{martorano24} find steep size--mass relations and strong redshift evolution for massive quiescent galaxies, in good agreement with our high-mass branch. \cite{kawinwanichakij26} likewise support a steep high-mass quiescent relation at high redshift that is consistent with our results. \cite{cutler24,cutler25} are also broadly consistent with our interpretation that low-mass and high-mass quiescent galaxies behave as distinct populations, with the low-mass population following a much shallower relation than the massive population.

The simulation comparison shown in Figure~\ref{fig:spl_smr_qg} is more mixed. The simulated quiescent relations are qualitatively consistent with ours in the sense that they also produce compact massive quiescent galaxies. Still, they predict systematically larger sizes for the most massive quiescent galaxies at $z<2.2$ and a steeper high-mass relation than we observe. Thus, for quiescent galaxies, the simulations reproduce the broad trend but not the detailed normalization and slope at the highest masses.

Overall, these comparisons show that our quiescent-galaxy results fit naturally within the current literature while extending the analysis to lower stellar masses and to uniformly measured rest-frame near-infrared sizes. The main persistent offset is that rest-frame optical studies generally find larger sizes, while the main persistent physical conclusion is unchanged: low-mass quiescent galaxies evolve much more weakly in size than their massive counterparts.

\vspace{0.2cm}

\subsection{Implications of the Size--mass Relation of Low-mass Quiescent Galaxies}\label{sec:implications}

The redshift evolution of the size--mass relation of star-forming galaxies and massive quiescent galaxies has been extensively discussed in the literature (e.g. \citealt{ward24,jia24,ormerod24,ito24,ji26}). We will not repeat that discussion here. Instead, we focus on the size--mass relation of low-mass quiescent galaxies, which shows little redshift evolution. To the best of our knowledge, among rest-frame NIR size measurements with mass completeness down to $M_{\star}\approx10^8M_{\odot}$, our study is the first to demonstrate this lack of evolution out to $z\sim4$.

The redshift evolution of the low-mass quiescent size--mass relation mainly depends on two factors: (1) the quenching timescale (long vs. short) and (2) the galaxy size change during and after quenching. The latter can be informed by resolved color or SFR gradients, since negative color gradients (bluer outskirts) are consistent with inside-out growth and increasing effective radii, whereas positive gradients (bluer centers) point to centrally concentrated growth or outside-in quenching that can reduce or maintain effective radii \citep{stephenson24}. While environmental quenching is a plausible channel for low-mass galaxies, particularly at low and intermediate redshift \citep[e.g.,][]{cutler24, hamadouche25}, the satellite fraction decreases toward higher redshift, so by $z\sim1$--$2$ the observed trends may increasingly reflect intrinsic galaxy evolution (e.g., compaction, disk fading, or centrally concentrated residual star formation) rather than environment alone. We therefore present the following four scenarios as illustrative pathways spanning a range of quenching timescales and structural responses, which may be realized by environmental and/or internal processes. A complementary way to view these scenarios is in terms of how galaxies move along and scatter around the size--mass relation. At higher masses ($M_{\star}\gtrsim10^{10}\,M_\odot$), the “parallel-track” picture \citep{vandokkum15} provides a useful framework for the transition from star-forming to quiescent systems, while at lower masses high-resolution simulations suggest bursty star formation and compaction or inside-out quenching can drive short-timescale, oscillatory excursions in size that may contribute to an apparent flattening of the low-mass quiescent relation (e.g., \citealt{mcclymont25}). 

\begin{figure*}
\centering
\includegraphics[width=\textwidth]{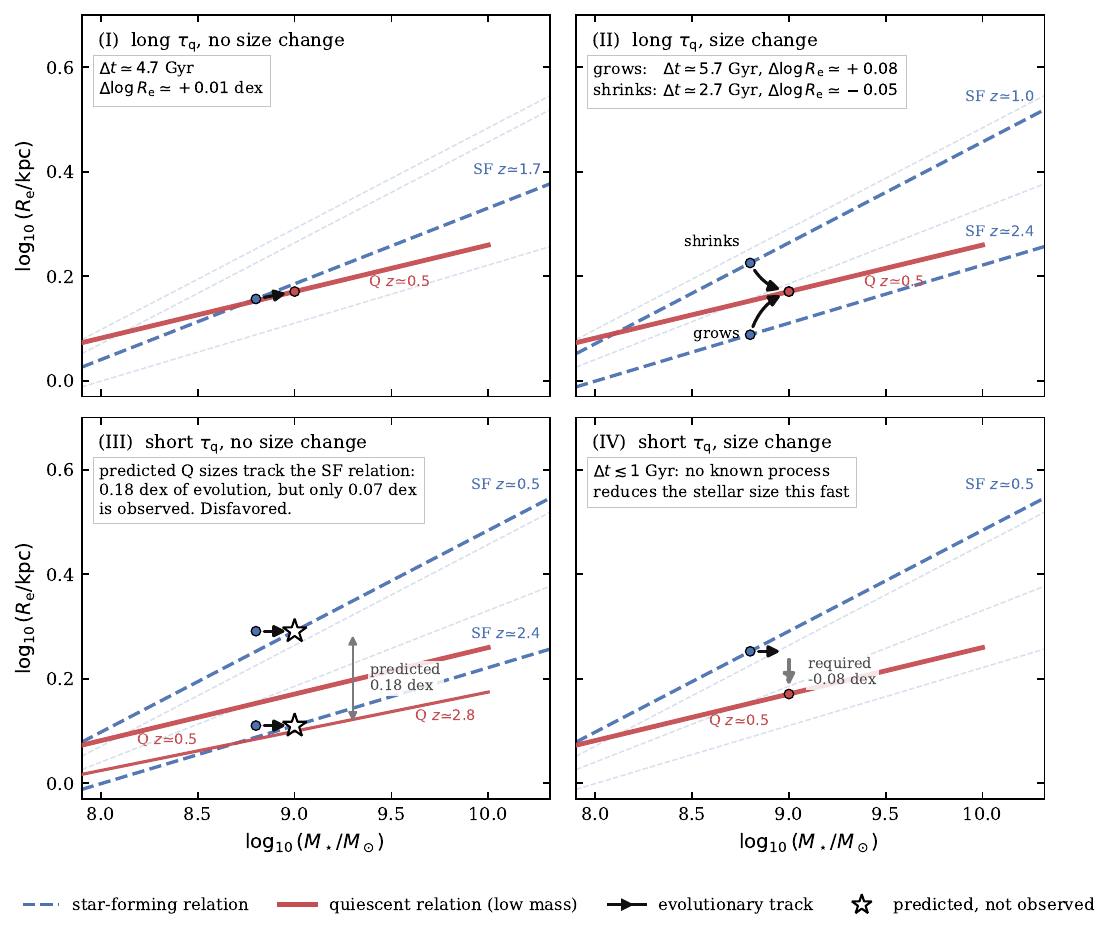}
\caption{Illustrative evolutionary tracks in the size--mass plane for the four
quenching scenarios of Section~\ref{sec:implications}. Blue dashed lines are our
best-fit star-forming relations (Table~\ref{tab:sfg_fits}) and red solid lines our
best-fit low-mass quiescent relations (Table~\ref{tab:qg_split}), evaluated at the
median redshift of each bin; faint dashed lines show the remaining star-forming
relations for reference. All four panels share the same descendant, a quiescent
galaxy with $M_\star = 10^{9}\,M_\odot$ at $z\simeq0.5$ (filled red circle), and
differ only in the epoch and size of the star-forming progenitor (filled blue
circle) and hence in the implied quenching timescale $\tau_{\rm q}$. Progenitors
are drawn $0.2$ dex less massive than their descendants, corresponding
to net stellar mass growth during quenching; because the low-mass relations are
nearly flat, 
the implied timescales are unchanged, and the required size changes shift by $\leq0.04$ dex, if this assumption is relaxed.
Panel (III) shows why short-timescale quenching without size change is
disfavored: the predicted descendants (open stars) inherit the strongly evolving
star-forming normalization and would be separated by $0.18$~dex between
$z\simeq2.8$ and $z\simeq0.5$, whereas the observed quiescent relations differ by
only $0.07$~dex over the same interval. Panel (IV) requires a size reduction of
$-0.08$~dex within $\lesssim1$~Gyr, which no known process delivers on that
timescale, so it reduces in practice to Scenario~(II).}
\label{fig:scenarios}
\end{figure*}

{\it (I) Long quenching timescale and no size change.} This scenario provides a simple explanation for why low-redshift quiescent galaxies have sizes similar to those of higher-redshift star-forming galaxies. Quiescent galaxies at low redshifts take a long time to quench, during which their sizes do not change, allowing them to retain the sizes of their star-forming progenitors. For example, the {\it right} panel of Figure \ref{fig:smr_sfqg_sbpl} shows that, on average, a quiescent galaxy with $M_{\star}\sim10^9\,M_\odot$ at $z\sim0.5$ has a size similar to that of a star-forming galaxy with $M_{\star}\sim10^9\,M_\odot$ at $z\sim1.7$. The cosmic time between these two redshifts, $\sim 4.7$ Gyr, is therefore roughly the quenching timescale in this scenario. Similarly, a quiescent galaxy with $M_{\star}\sim10^9\,M_\odot$ at $z\sim1.7$ has a size similar to that of a star-forming galaxy with $M_{\star}\sim10^9\,M_\odot$ at $z\sim2.4$, implying a quenching timescale of $\sim 1.1$ Gyr (i.e., the cosmic time between $z\sim2.4$ and $z\sim1.7$). Long quenching timescales for low-mass galaxies have been reported in previous studies (\citealt{wetzel13,wetzel15,guo17,guo21}). However, most environmental processes that operate on such long timescales, e.g., starvation, strangulation, tidal stripping, and group preprocessing, tend to change both the morphology and the size of galaxies, making this scenario somewhat unlikely.

To quantify this idea beyond comparisons of median relations, we perform a ``matched-distribution'' test in which the size distribution of quiescent galaxies in a given redshift and mass bin is treated as a template and compared to the size distributions of star-forming galaxies at earlier epochs. Specifically, for each quiescent reference bin $(z_{\rm Q},\,M_{\star,{\rm Q}})$ we compute two-sample Kolmogorov--Smirnov (KS) statistics between the quiescent $\log_{10} (R_e/\rm kpc)$ distribution and the $\log_{10} (R_e/\rm kpc)$ distributions of star-forming galaxies across redshift and mass, restricting the search to physically plausible progenitors with $z_{\rm SF}\ge z_{\rm Q}$ and $M_{\star,{\rm SF}}\ge M_{\star,{\rm Q}}$. We then identify the closest correspondence as the case with the minimum KS distance $D$ among comparisons with $p>0.1$.

The mass-ordering condition applied above requires further comment. Our original
criterion, $M_{\star,\rm SF} \ge M_{\star,\rm Q}$, was motivated by post-quenching
stellar mass loss: a stellar population loses of order 10--20\% of its
mass to stellar evolution over a few Gyr, so a descendant observed several Gyr
after quenching is expected to be somewhat less massive than the population that
formed it. This reasoning applies cleanly only if star formation ceases quickly.
In the long-timescale scenarios that our results favor, the progenitor continues
to form stars for several Gyr after the epoch at which it is matched, and the net
mass evolution is then positive. Under those scenarios the opposite ordering,
$M_{\star,\rm SF} \le M_{\star,\rm Q}$, is the physically appropriate one.

Because both low-mass relations are shallow ($\alpha \lesssim 0.2$; Tables~\ref{tab:sfg_fits} and \ref{tab:qg_split}), shifting the comparison by $0.25$ dex in stellar mass changes the predicted size by $\lesssim0.05$ dex, well within the intrinsic scatter, so the low-mass matched-distribution test is sensitive mainly to the normalization offset rather than to the mass-ordering assumption.

For low-mass quiescent galaxies, we find several bins where the quiescent size distributions are statistically consistent with those of star-forming galaxies at higher redshift, with modest KS distances ($D\simeq0.05$--0.13) and $p\simeq0.2$--0.9. In particular, quiescent galaxies at $z\simeq0.5$ in the bins $\log_{10}(M_\star/M_\odot)=8.0$--8.5, 8.5--9.0, and 9.0--9.5 have their closest matches to star-forming galaxies at $z\simeq2.4$, typically at slightly higher stellar mass. 
Under the ``no size-change'' interpretation, the corresponding lookback-time separation, $\Delta t \approx 5.7$ Gyr between $z\simeq2.4$ and $z\simeq0.5$, provides an effective quenching timescale. Likewise, for quiescent galaxies at $z\simeq1.0$ we find closest correspondences at $z\simeq2.4$ for $\log_{10}(M_\star/M_\odot)\lesssim9$, while the $\log_{10}(M_\star/M_\odot)=9.0$--9.5 bin is most consistent with star-forming galaxies at $z\simeq1.7$; these imply $\Delta t\approx3.1$ Gyr and $\approx2.0$ Gyr, respectively. However, for quiescent galaxies at $z\simeq1.7$ acceptable matches occur at $z\simeq2.4$--3.4, implying shorter $\Delta t\sim1$--2 Gyr.

These matched-distribution comparisons support the qualitative picture that low-mass quiescent galaxies can be consistent with slowly quenched descendants of earlier star-forming systems without requiring substantial size evolution. 

{\it (II) Long quenching timescale and size change.} This scenario retains the long quenching timescale but allows galaxies to change their size during or after quenching. 
If galaxies grow in size during or after quenching (e.g., via minor mergers and post-quenching structural evolution, e.g., \citealt{genel18,furlong17,McCarthy12}), then they would require a longer quenching timescale than in Scenario (I). Environmental processes such as starvation or strangulation \citep{peng15} and harassment \citep{moore96} can set long quenching timescales in satellites (e.g., \citealt{wetzel13,foltz18,fillingham15}).
For example, a quiescent galaxy with $M_{\star}\sim10^9M_\odot$ at $z\sim0.5$ in the {\it right} panel of Figure \ref{fig:smr_sfqg_sbpl} would need to begin quenching at $z\sim2.4$ rather than at $z\sim1.7$ as in Scenario (I) to account for the size increase from a star-forming galaxy at $z\sim2.4$ to a quiescent one at $z\sim0.5$, resulting in a quenching timescale of $\sim 5.7$ Gyr. However, if galaxy sizes decrease during quenching (e.g., through tidal stripping or group preprocessing), the quenching timescale can be shorter. For example, a quiescent galaxy with $M_{\star}\sim10^9\,M_\odot$ at $z\sim0.5$ could begin quenching at $z\sim1.0$, resulting in a quenching timescale of $\sim 2.7$ Gyr. Galaxies can also decrease their half-light radii by increasing their central mass density. Slow quenching with residual star formation in the inner regions of galaxies is consistent with this scenario, as discussed in \cite{guo21}. Additionally, fading of the outer stellar disk after star formation ceases in a few Gyrs may further contribute to a smaller observed half-light radius.

{\it (III) Short quenching timescale and no size change.} This scenario is the most unlikely one. If the quenching timescale is only a few hundred Myr, newly quenched galaxies will retain the size of their lower redshift counterparts, which is larger than the sizes of galaxies quenched earlier at higher redshifts. This progenitor bias would result in a steady increase in the average size of the quiescent population toward lower redshifts. It has been used to explain the redshift evolution of the size--mass relation of massive quiescent galaxies (\citealt{lilly-carollo16,fagioli16,williams17,ji-giavalisco23,ji26}). However, the lack of redshift evolution in the sizes of low-mass quiescent galaxies we find here does not support this scenario.

{\it (IV) Short quenching timescale and size change.} In this scenario, galaxy sizes can only decrease during quenching. Otherwise, the redshift evolution of the size--mass relation would be even stronger than in Scenario (III). Ram-pressure stripping can remove gas from the galaxy outskirts in a few hundred Myr, but it cannot reduce the stellar size on such a short timescale. Instead, the remaining gas in the inner regions may lead to residual central star formation, which, over longer periods, can reduce the effective radius, similar to Scenario (II).

Overall, we speculate that environmental processes can quench star formation in low-mass galaxies through a long, gradual pathway that may also be accompanied by modest size evolution. For galaxies with $10^9\,M_\odot \lesssim M_{*} \lesssim 10^{9.5}\,M_\odot$, this process may take a few Gyr, during which galaxy sizes 
may decrease by $\sim0.05$--$0.08$ dex ($10$--$17\%$)
At lower masses ($M_{*} \sim 10^{8}$--$10^9\,M_\odot$), the similar sizes of star-forming and quiescent galaxies suggest either a shorter quenching timescale and/or minimal structural change during quenching. This mass dependence of the quenching timescale is consistent with local observations (e.g., \citealt{wetzel15}). More generally, slow quenching combined with modest structural evolution, such as disk fading and/or centrally concentrated residual star formation, can reconcile the weak redshift evolution of the low-mass quiescent size–mass relation.

\subsection{Comparison with Literature Quenching Timescales}
\label{sec:tq_lit}

Table~\ref{tab:tq} places the effective quenching timescales implied by our
scenarios alongside determinations from the literature. Our Scenario~(I) values,
derived from the matched-distribution test, span
$\Delta t\simeq1$--$6$\,Gyr and decrease toward higher redshift, which is the
expected behavior if the timescale scales with the dynamical or Hubble time
rather than being a fixed interval.

At $M_\star\simeq10^9$--$10^{9.5}\,M_\odot$ our $\Delta t\simeq2$--$3$\,Gyr at
$z\simeq1$ is comparable to the satellite quenching timescales inferred from
group and cluster samples \citep{wetzel13,foltz18}, and to the strangulation
timescale of \citet{peng15}. At lower masses,
$M_\star\simeq10^8$--$10^9\,M_\odot$, the Local Group and low-redshift satellite
literature favors considerably shorter timescales
\citep{fillingham15,wetzel15}, which is consistent with our finding that the
sizes of star-forming and quiescent galaxies converge at the lowest masses and
therefore require little or no lag between the two populations.

The comparison is however only partial, because most literature timescales are
defined relative to infall into a host halo, whereas ours is defined as the
lookback interval between statistically matched size distributions and is
agnostic to the physical trigger. Our values should therefore be read as upper
limits on an infall-referenced timescale, since a galaxy may spend some time as
a satellite before quenching begins.

\begin{deluxetable*}{llccl}
\tablecaption{Quenching timescales compared to the literature.\label{tab:tq}}
\tablehead{
\colhead{Source} & \colhead{Mass range} & \colhead{Redshift} &
\colhead{$\Delta t$ (Gyr)} & \colhead{Expected size change}
}
\startdata
This work, Scenario (I)  & $10^{8}$--$10^{9.5}$ & $z\simeq0.5$ & 5.7 & none assumed \\
This work, Scenario (I)  & $10^{8}$--$10^{9.5}$ & $z\simeq1.0$ & 2.0--3.1 & none assumed \\
This work, Scenario (I)  & $10^{8}$--$10^{9.5}$ & $z\simeq1.7$ & 1--2 & none assumed \\
This work, Scenario (II) & $10^{9}$--$10^{9.5}$ & $z\simeq0.5$ & 2.7--5.7 & $-0.05$ to $+0.08$ dex
\\
\citet{wetzel13}       & $10^{9.5}$--$10^{10.5}$ & $z\sim0$ & $\sim4$--6 & not constrained \\
\citet{wetzel15}       & $<10^{8}$ & $z\sim0$ & $<2$ & not constrained \\
\citet{fillingham15}   & $10^{8}$--$10^{9}$ & $z\sim0$ & $\sim2$ & not constrained \\
\citet{peng15}         & $>10^{10}$ & $z\sim0$ & $\sim4$ & none assumed \\
\citet{foltz18}        & $>10^{10}$ & $1<z<1.5$ & $\sim1.3$--1.7 & not constrained \\
\citet{guo21}          & $10^{9}$--$10^{10}$ & $z\sim0.7$ & $\gtrsim2$ & inner SF, $R_{\rm e}$ decrease \\
\enddata
\tablecomments{Literature timescales are generally referenced to the epoch of
infall into a host halo, whereas ours is the lookback interval between matched
size distributions. Values are therefore indicative rather than directly
equivalent.}
\end{deluxetable*}

\section{Conclusions}\label{sec:conclusions}

Using deep and high-resolution JWST/NIRCam imaging from CEERS and JADES, we measure rest-frame $\sim 1\,\mu$m effective radii for galaxies spanning
$\log_{10}(M_\star/M_\odot)\sim 8$--12 over $0<z<4$, and we quantify the evolution
of the stellar mass--size relation separately for star-forming and quiescent
galaxies. We summarize our main results as follows.

\begin{enumerate}

\item
The star-forming galaxy size--mass relation is well described by a \emph{single power-law} model across the full stellar-mass range and at all redshifts probed in this work. Toward higher redshift, or earlier cosmic time, the intercept (or normalization) of the relation (i.e., the effective radius evaluated at $M_\star \sim 10^{10.7}\,M_\odot$) decreases, the intrinsic scatter decreases, and the slope becomes progressively flatter.

\item
The quiescent galaxy size--mass relation is \emph{not} well described by a single power law. Instead, it requires two components, which can be parameterized either as a smoothly broken power law or as a double power law, with a transition stellar mass of $M_\star \sim 10^{10}\,M_\odot$. In the following bullet points, we refer to the double power-law model.

\item
At fixed stellar mass, massive quiescent galaxies ($M_\star \gtrsim 10^{10}\,M_\odot$) increase in size with cosmic time (i.e., they are larger at lower redshift). The slope of the massive quiescent galaxy size--mass relation becomes steeper with cosmic time.

\item
The low-mass quiescent galaxy ($M_\star \lesssim 10^{10}\,M_\odot$) size--mass relation has a nearly flat slope, indicating a very shallow dependence of size on stellar mass. The normalization of the relation shows little, if any, evolution with cosmic time, implying weak size evolution for low-mass quiescent galaxies out to $z\sim 4$.

\item
Our best-fit relations for both star-forming and quiescent galaxies align well with recent measurements in the literature, while extending the size--mass analysis to (i) lower stellar masses, (ii) earlier cosmic times, and (iii) wider and deeper combined samples. These measurements provide new constraints for models of galaxy formation and quenching in the low-mass (dwarf) regime.

\end{enumerate}

This work provides some of the first robust constraints on the stellar mass--size relation of low-mass galaxies at cosmic noon ($z\sim 1$--$3$) and cosmic dawn ($z\approx 4$). The weak size evolution and flat size--mass slope of low-mass quiescent galaxies suggest that their quenching and structural transformation may proceed gradually, potentially implying longer quenching timescales than for massive quiescent systems. Recent theoretical models also suggest that bursty star formation and central compaction can produce coupled excursions in SFR and size, yielding oscillatory size evolution and even temporary partial quenching at low masses, which offers a complementary interpretation of the observed flattening \citep{mcclymont25}. Discriminating among these specific pathways will require additional resolved information, for example, rest-frame color gradients and stellar population gradients (SFR, age, metallicity, dust), which we plan to pursue in future work.

\section{Data Availability}

This work is based on publicly available data. The CEERS NIRCam imaging is
available from the Mikulski Archive for Space Telescopes (MAST) as a High Level
Science Product \citep{Finkelstein2023data}, and the JADES NIRCam imaging of
GOODS-North and GOODS-South is likewise available from MAST
\citep{JADES2023data}. The ASTRODEEP-JWST photometric and photometric redshift
catalogs are available from the Centre de Donn\'ees astronomiques de Strasbourg
\citep{Merlin2024vizier} and from the ASTRODEEP website.
The GALFIT output catalogs and the injection--recovery mock catalogs produced for this work will be made publicly available upon publication.

\facilities{HST, JWST (NIRCam)}

\software{ASTROPY \citep{2013A&A...558A..33A,2018AJ....156..123A,2022ApJ...935..167A}, SOURCE EXTRACTOR \citep{1996A&AS..117..393B}, SEP \citep{barbary2016}, EAZY \citep{brammer08}, GALFIT \citep{peng02,peng10}, EMCEE \citep{emcee_foreman13}, PHOTUTILS \citep{bradley22,bradley25}, NUMPY \citep{vanderwalt11}, SCIPY \citep{virtanen2020}, MATPLOTLIB \citep{hunter07}, STPSF \citep{perrin12,perrin14}
}

\bibliography{sample7}{}
\bibliographystyle{aasjournalv7}

\end{document}